\documentclass[aps,prl,reprint,superscriptaddress,longbibliography]{revtex4-2}
\usepackage[T1]{fontenc}
\usepackage{amsmath,amssymb}
\usepackage{graphicx}
\usepackage{xcolor}
\usepackage[colorlinks=true,linkcolor=blue,citecolor=blue,urlcolor=blue]{hyperref}
\usepackage{booktabs}
\usepackage{siunitx}
\usepackage{bm}
\usepackage[capitalise]{cleveref}

\definecolor{myred}{rgb}{0.8,0,0}

\newcommand{\vect}[1]{\bm{#1}}
\newcommand{\erf}{\operatorname{erf}}
\newcommand{\erfc}{\operatorname{erfc}}
\newcommand{\stc}{\mathrm{sTC}}
\newcommand{\sr}{\mathrm{SR}}
\newcommand{\lr}{\mathrm{LR}}

\newcommand{\MarylandMath}{Department of Mathematics, University of Maryland, College Park, MD 20742, USA}
\newcommand{\MarylandQuICS}{Joint Center for Quantum Information and Computer Science, University of Maryland, College Park, MD 20742, USA}
\newcommand{\MarylandChemistry}{Department of Chemistry and Biochemistry, University of Maryland, College Park, MD 20742, USA}
\newcommand{\MarylandIPST}{Institute for Physical Science and Technology, University of Maryland, College Park, MD 20742, USA}

\begin{document}
\title{Hybrid Functionals for Covalent and Molecular Crystals at the All-Electron Basis-Set and Thermodynamic Limits}
\author{Gengzhi Yang}
\affiliation{\MarylandMath}
\affiliation{\MarylandQuICS}

\author{Hong-Zhou Ye}
\email{hzye@umd.edu}
\affiliation{\MarylandChemistry}
\affiliation{\MarylandIPST}

\date{\today}

\begin{abstract}
Hybrid density functionals are widely used for solids, but their intrinsic accuracy is difficult to establish: exact exchange converges slowly to the thermodynamic limit (TDL), and most periodic calculations rely on pseudopotentials.
We remove both sources of error for global and range-separated hybrids alike by extending the smoothed truncated Coulomb kernel to the long-range Coulomb interaction, which yields exponential convergence to the TDL for gapped systems in all-electron Gaussian-basis calculations.
At the complete-basis-set limit and the TDL, only PBE0 and HSE06 among six hybrids are accurate for both seven covalent semiconductors and the 23 molecular crystals of the X23 set, rivaling local coupled-cluster singles and doubles for the semiconductors.
Range-separated hybrids with large long-range exact-exchange fractions underbind every semiconductor, yet $\omega$B97X-D4 reproduces diffusion Monte Carlo lattice energies of the molecular crystals with a mean absolute error of 2.2~kJ/mol, as closely as the best coupled-cluster results do.
For molecular crystals, the dispersion correction matters more than the rung of the functional.
\end{abstract}

\maketitle

Hybrid density functionals, on the fourth rung of Jacob's ladder of Kohn--Sham density functional theory (DFT)~\cite{kohn1965self,perdew2001jacob}, mix a fraction of exact exchange into the exchange--correlation (XC) energy~\cite{becke1993new,perdew1996rationale} and generally improve upon semilocal functionals for the band gaps and structures of semiconductors and insulators~\cite{jones2015density,heyd2005energy,paier2006screened,tran2016rungs,zhang2018performance}.
Range-separated hybrid (RSH) functionals further use different fractions of exact exchange at short and long range~\cite{iikura2001long,heyd2003hybrid,yanai2004new}, which can describe, e.g., the screening of exchange in solids~\cite{heyd2003hybrid} or the correct long-range asymptotics of exchange in molecules~\cite{iikura2001long,yanai2004new}.
RSHs with full long-range exact exchange, such as $\omega$B97X-V and $\omega$B97M-V, are among the most accurate density functionals for molecules~\cite{mardirossian2017thirty}.
Whether this accuracy carries over to solids, and which hybrid suits which class of solids, remains unclear because assessments of hybrids for solids are confounded by numerical errors: the Coulomb singularity of exact exchange slows the convergence to the thermodynamic limit (TDL), and most periodic hybrid calculations rely on pseudopotentials, whose errors can be non-negligible for cohesive energies~\cite{lejaeghere2016reproducibility,bosoni2024verify,fuchs2002cohesive,li2026reaching}, especially when semilocal pseudopotentials are used with hybrid functionals~\cite{yang2018hybrid,yang2023range}.
An unambiguous assessment therefore requires all-electron calculations converged to both the complete-basis-set (CBS) limit and the TDL.

Approaches to the exchange singularity include the probe-charge Ewald method~\cite{ewald1921berechnung,massidda1993hartree,paier2005perdew,broqvist2009hybrid}, auxiliary functions~\cite{gygi1986self}, staggered meshes~\cite{quiton2024staggered}, the minimum-image convention~\cite{irmler2018robust}, and truncated Coulomb (TC) interactions~\cite{spencer2008efficient,sundararaman2013regularization}.
TC interactions are attractive because restricting the interaction to a bounded domain suppresses spurious interactions between periodic images of orbital-pair densities and accelerates the convergence for gapped systems.
TC is most straightforward in plane-wave calculations with pseudopotentials~\cite{spencer2008efficient,sundararaman2013regularization} and is also available in Gaussian-basis codes such as CP2K~\cite{kuhne2020cp2k,iannuzzi2026cp2k,guidon2009robust}, Q-Chem~\cite{shao2015advances,lee2022faster}, and PySCF~\cite{sun2018pyscf,sun2020recent,sun2026python} through the Gaussian-and-plane-wave method~\cite{lippert1997hybrid,vandevondele2005quickstep}.
All-electron implementations with spherical truncation exist for augmented plane waves~\cite{tran2011implementation,blaha2020wien2k}, numeric atom-centered orbitals~\cite{levchenko2015hybrid,kokott2024efficient,ren2021all,blum2009ab}, and Gaussian-type orbitals~\cite{heyd2005energy,guidon2009robust,bussy2024efficient,g16,furche2014turbomole,balasubramani2020turbomole}, and global and range-separated hybrids have long been used in all-electron Gaussian-basis calculations with CRYSTAL~\cite{erba2023crystal23}.
Spherical truncation, however, converges exponentially only for nearly isotropic supercells.
Wigner--Seitz (WS) truncation~\cite{sundararaman2013regularization} adapts to the supercell shape and thus retains exponential convergence also for the anisotropic cells common among molecular crystals, but its direction-dependent boundary breaks the radial symmetry exploited in all-electron implementations.
Our smoothed TC (sTC) kernel~\cite{yang2026smoothed} overcame this obstacle for Hartree--Fock (HF) exchange, and hence for global hybrids, with all-electron Gaussian basis sets.
RSHs, however, additionally involve the long-range kernel $\erf(\alpha|\bm{r}|)/|\bm{r}|$, whose Coulomb tail has not yet been treated within the sTC framework.

\begin{figure}
    \centering
    \includegraphics[width=0.99\linewidth]{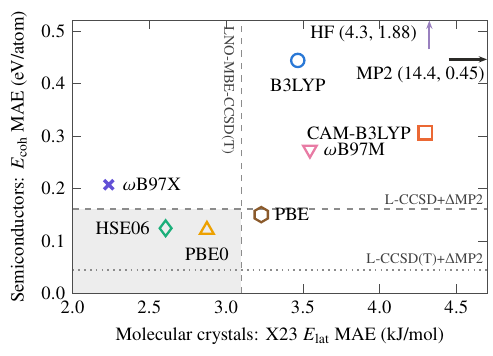}
    \caption{Mean absolute error (MAE) of the semiconductor $E_{\mathrm{coh}}$ (relative to experiment~\cite{schimka2011improved}) versus MAE of the D4-corrected X23 $E_{\mathrm{lat}}$ (relative to DMC~\cite{della2024accurate}) for HF, PBE, and six hybrids at the CBS limit and the TDL. Horizontal lines mark the semiconductor MAEs of L-CCSD+$\Delta$MP2 and L-CCSD(T)+$\Delta$MP2~\cite{yu2026correlation}; the vertical line marks the X23 MAE of LNO-MBE-CCSD(T) relative to DMC~\cite{shi2026efficient}. Off-scale values are given as (X23, semiconductor) MAEs; the MP2 values~\cite{yu2026correlation,liang2023can} are without D4.}
    \label{fig:transferability}
\end{figure}

Here, we extend sTC to the long-range Coulomb kernel, making all-electron calculations with global hybrids and RSHs converge exponentially to the TDL for gapped systems, and assess six hybrids at the CBS limit and the TDL: the global hybrids PBE0~\cite{adamo1999toward,ernzerhof1999assessment} and B3LYP~\cite{becke1993density,stephens1994ab}, the screened hybrid HSE06~\cite{heyd2003hybrid,krukau2006influence}, and three RSHs with nonzero long-range exact exchange, CAM-B3LYP~\cite{yanai2004new}, $\omega$B97X~\cite{mardirossian2014omegab97xv}, and $\omega$B97M~\cite{mardirossian2016omegab97mv}, along with HF and PBE~\cite{perdew1996generalized}.
We compute the lattice constants $a_0$, bulk moduli $B_0$, and cohesive energies $E_{\mathrm{coh}}$ of seven covalent semiconductors and the D4-corrected~\cite{caldeweyher2019generally,caldeweyher2020extension} lattice energies $E_{\mathrm{lat}}$ of the 23 molecular crystals in the X23 set~\cite{otero2012benchmark,reilly2013understanding}.
With numerical errors well below chemical accuracy, three conclusions emerge (\cref{fig:transferability}).
First, only the PBE-based hybrids PBE0 and HSE06 are accurate for both classes of solids, matching or outperforming local coupled-cluster singles and doubles (L-CCSD) for the semiconductors.
Second, the RSHs with large long-range exact-exchange fractions underbind every semiconductor, even though $\omega$B97X-D4 is the most accurate functional for the molecular crystals; accuracy for one class of solids is thus no guarantee of accuracy for the other.
Third, for molecular crystals, the dispersion correction outweighs the rung of the functional: with D4, the best hybrids agree with diffusion Monte Carlo (DMC) as closely as the best coupled-cluster results do, whereas even HF-D4 outperforms second-order M{\o}ller--Plesset perturbation theory (MP2).

\paragraph*{Long-range sTC kernel.}
Hybrid functionals require exchange integrals over an interaction kernel $v$, which in reciprocal space involve its Fourier transform $\tilde{v}(\bm{q})$ at $\bm{q} = \bm{G}+\bm{k}-\bm{k}'$, where $\bm{G}$ is a reciprocal lattice vector and $\bm{k}$ and $\bm{k}'$ are crystal momenta [\cref{eqn:reciprocal-eri}].
For $v(\bm{r}) = 1/|\bm{r}|$, $\tilde{v}(\bm{q}) = 4\pi/|\bm{q}|^2$ is singular at $\bm{q} = \bm{0}$.
Let $A$ denote the WS cell of the Born--von K\'arm\'an (BvK) supercell associated with the $\bm{k}$-point sampling and $\chi_A$ its indicator function.
Truncating $1/|\bm{r}|$ to $A$ removes the singularity but introduces a discontinuity at the WS boundary that is costly to integrate over with all-electron basis functions~\cite{guidon2009robust,irmler2018robust}.
The sTC framework~\cite{yang2026smoothed} instead smooths only the excluded interaction: for a general kernel $v(\bm{r})$ and $v_A(\bm{r}) := \chi_A(\bm{r}) v(\bm{r})$,
\begin{equation}\label{eqn:smoothing}
\begin{split}
 v_{\text{sTC}}(\bm{r};\omega) &=v(\bm{r}) -
 \left[g_{\omega}*(v-v_A)\right](\bm{r}),
 \\
 g_{\omega}(\bm{r}) &=\frac{\omega^3}{\pi^{3/2}}e^{-\omega^2|\bm{r}|^2},
\end{split}
\end{equation}
where $*$ denotes convolution, so that the singular short-distance part $v_A$ is barely affected.
For $v(\bm{r}) = 1/|\bm{r}|$, \cref{eqn:smoothing} becomes
\begin{equation}\label{eqn:stc}
 v_{\stc}(\bm{r};\omega)
  =\frac{\erfc(\omega |\bm{r}|)}{|\bm{r}|}+(g_{\omega}*v_A)(\vect r),
\end{equation}
where the first term, denoted $v^{\sr}$, is short-range in real space, and the Fourier components of the second, $\tilde{v}_A(\bm{q})e^{-|\bm{q}|^2/4\omega^2}$, decay exponentially.
Integrals over $v_{\stc}$ thus split into a real-space part over $v^{\sr}$, computed with standard short-range Gaussian integrals~\cite{sun2015libcint,valeev2026libint,asadchev2023high}, and a reciprocal-space part over $g_\omega * v_A$, the split exploited by existing range-separated algorithms~\cite{ye2021fast,sun2023exact,yang2026smoothed}.

RSHs require exchange integrals over the kernel~\cite{heyd2003hybrid,yanai2004new,chai2008long}
\begin{equation}
\label{eqn:rsh-vanilla-kernel}
\begin{split}
    v^{\text{RSH}}(\bm{r},\alpha) &= c_{\sr}\frac{\erfc(\alpha |\bm{r}|)}{|\bm{r}|} + c_{\lr}\frac{\erf (\alpha |\bm{r}|)}{|\bm{r}|}\\
    &= \frac{c_{\sr}}{|\bm{r}|} - (c_{\sr} - c_{\lr}) \frac{\erf(\alpha |\bm{r}|)}{|\bm{r}|},
\end{split}
\end{equation}
where $c_{\sr}$ and $c_{\lr}$ are the short- and long-range exact-exchange fractions and $\alpha$ sets the length scale of the transition. This form covers global hybrids ($c_{\sr} = c_{\lr}$), screened hybrids ($c_{\lr}=0$), long-range-corrected hybrids ($c_{\lr}=1$), and general RSHs.
The long-range kernel $v^{\lr}(\bm{r},\alpha) := \erf(\alpha|\bm{r}|)/|\bm{r}|$ retains the Coulomb tail and hence the singularity.
Applying \cref{eqn:smoothing} to $v^{\lr}$ yields the long-range sTC kernel $v^{\lr}_{\stc}(\bm{r},\alpha;\omega)$ [\cref{eqn:lr-stc-real}], whose Fourier transform follows from the convolution theorem,
\begin{equation}\label{eqn:lr-stc-recip}
\begin{split}
\tilde{v}_{\stc}^{\lr}(\bm{G},\alpha;\omega)
&=
\frac{4\pi}{|\bm{G}|^2}
\left[
\exp\left(-\frac{|\bm{G}|^2}{4\alpha^2}\right)
-
\exp\left(-\frac{|\bm{G}|^2}{4\lambda^2}\right)
\right]\\
&\qquad{}+
\tilde{v}_{A}^{\lr}(\bm{G},\alpha)
\exp\left(-\frac{|\bm{G}|^2}{4\omega^2}\right),
\end{split}
\end{equation}
where $\lambda := \left(\omega^{-2}+\alpha^{-2}\right)^{-1/2}$, and $\tilde{v}^{\lr}_{A}$ is the Fourier transform of $v^{\lr}_{A} := \chi_A v^{\lr}$, computed by fast Fourier transform as for WS truncation~\cite{sundararaman2013regularization}.
Whereas the range-separation parameter $\alpha$ is part of the XC approximation, the smoothing parameter $\omega$ is a numerical parameter that only controls the smoothing of the truncated interaction.
Because the Fourier components of $v^{\lr}_{\stc}$ decay exponentially (\cref{fig:lr-stc}), it is evaluated entirely in reciprocal space.
Replacing $v^{\text{RSH}}$ by
\begin{equation}\label{eqn:rsh-stc}
    v^{\text{RSH}}_{\stc}(\bm{r},\alpha;\omega) := c_{\sr}v_{\stc}(\bm{r};\omega) - (c_{\sr} - c_{\lr}) v^{\lr}_{\stc}(\bm{r},\alpha;\omega)
\end{equation}
treats global and range-separated hybrids on the same footing: because $v^{\lr}_{\stc}$ joins $g_\omega * v_A$ in the reciprocal-space part, all-electron integrals over $v^{\text{RSH}}_{\stc}$ split in the same way as those over $v_{\stc}$.

\begin{figure}
    \centering
    \includegraphics[width=0.99\linewidth]{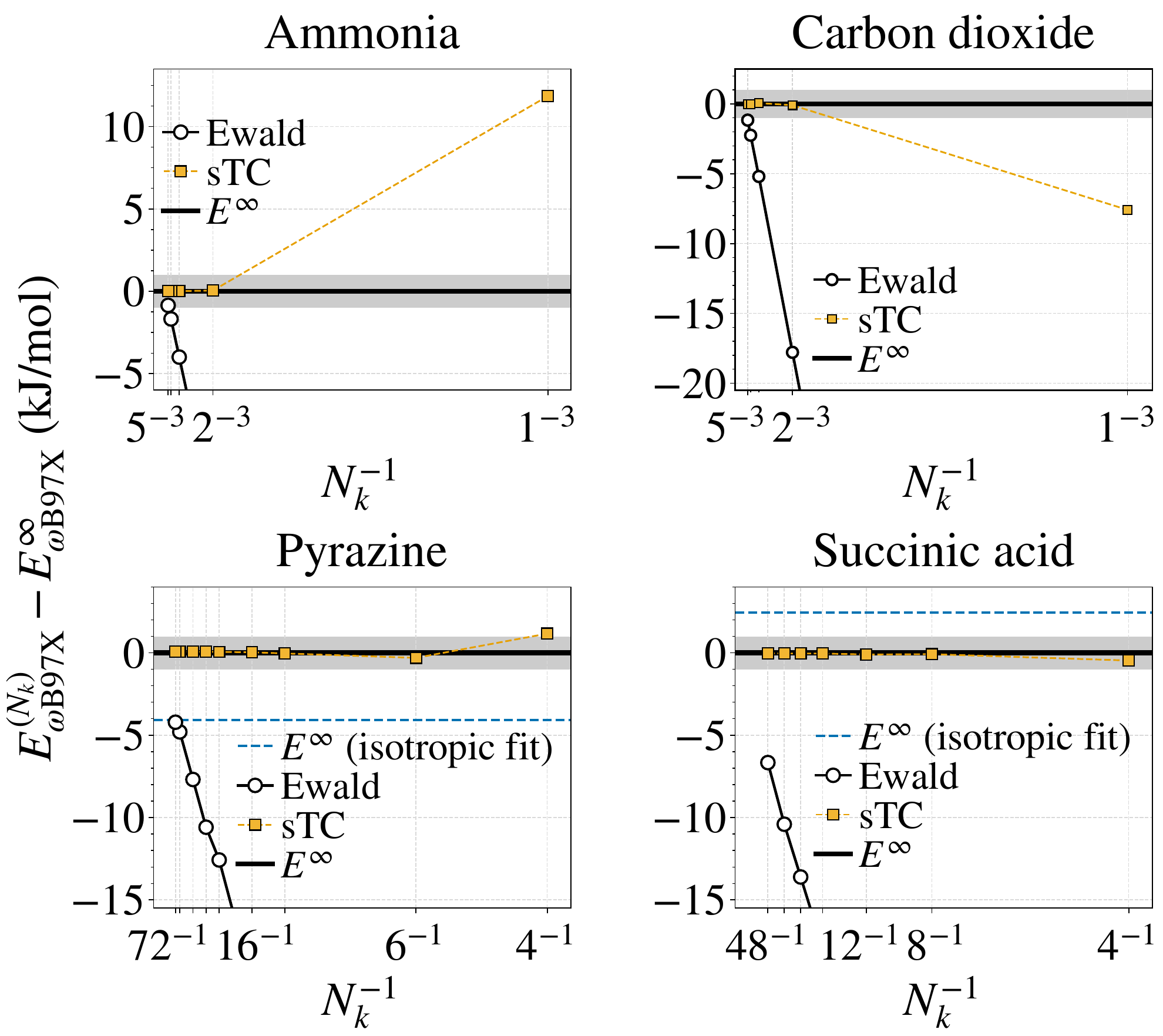}
    \caption{Finite-size errors of the $\omega$B97X total energies in the MINAO basis set~\cite{knizia2013intrinsic} relative to reference TDL energies $E^{\infty}$ extrapolated from Ewald calculations with \cref{eqn:ewald-extrapolate} (cubic crystals, uniform $n\times n\times n$ $\bm{k}$-meshes) or the shape-aware \cref{eqn:shape-aware} (anisotropic crystals, nonuniform $\bm{k}$-meshes that make the BvK supercell as isotropic as possible).
    For the anisotropic crystals, dashed lines mark the isotropic Ewald extrapolation [\cref{eqn:ewald-extrapolate}].
    Shaded bands mark $\pm 1$~kJ/mol.}
    \label{fig:fse-ammonia-co2-pyrazine-succinic}
\end{figure}

\begin{figure}
    \centering
    \includegraphics[width=0.99\linewidth]{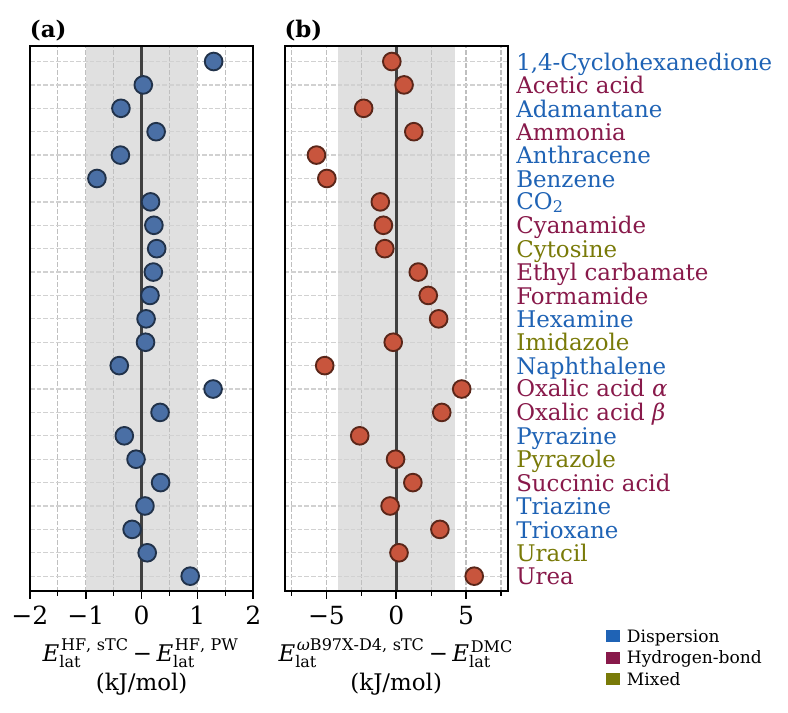}
    \caption{(a) Deviation of our sTC HF values of $E_{\mathrm{lat}}$ from the plane-wave HF values~\cite{shi2026efficient}; the shaded band marks $\pm 1$~kJ/mol.
    (b) Deviation of the $\omega$B97X-D4 values of $E_{\mathrm{lat}}$ from DMC~\cite{della2024accurate}; the shaded band marks $\pm 1$~kcal/mol.
    Colors indicate the dominant intermolecular interaction in each crystal.}
    \label{fig:HF-WB97X}
\end{figure}

\paragraph*{Numerical convergence.}
The $v^{\text{RSH}}_{\stc}$ kernel is designed to retain the exponential finite-size convergence of WS truncation for gapped systems, whose density matrices decay exponentially.
\Cref{fig:fse-ammonia-co2-pyrazine-succinic} tests this with $\omega$B97X in a minimal basis set for two cubic (ammonia and carbon dioxide) and two anisotropic (pyrazine and succinic acid) molecular crystals, against reference TDL energies extrapolated from probe-charge Ewald (hereafter Ewald) calculations, for the anisotropic crystals with a form that accounts for the shape of the $\bm{k}$-mesh (\cref{appendix:fse}).
Without extrapolation, the sTC energies agree with the reference to within 1~kJ/mol with at most eight $\bm{k}$-points, whereas the standard isotropic extrapolation of the Ewald energies misses it by 2--4~kJ/mol for the anisotropic crystals.
For the semiconductors, TDL total energies extrapolated from sTC and Ewald calculations agree to within 0.06~m$E_{\mathrm{h}}$ for both $\omega$B97X and HF (\cref{tab:sc7-tdl}).
For X23, our fine $\bm{k}$-meshes converge the minimal-basis HF energies to within 0.2~kJ/mol with 2 to 7 times fewer $\bm{k}$-points than recent plane-wave calculations~\cite{della2025accurate} (\cref{tab:x23-kmeshes} and Fig.~S1 in the Supplemental Material (SM)~\cite{SM}).
The resulting CBS-limit HF values of $E_{\mathrm{lat}}$ agree with independent plane-wave values~\cite{shi2026efficient} to within 1.0~kJ/mol for 21 of the 23 crystals and 1.3~kJ/mol at most [\cref{fig:HF-WB97X}(a)].
Our numerical errors are thus well below chemical accuracy (1~kcal/mol $\approx 4.2$~kJ/mol).

\begin{figure}
    \centering
    \includegraphics[width=0.99\linewidth]{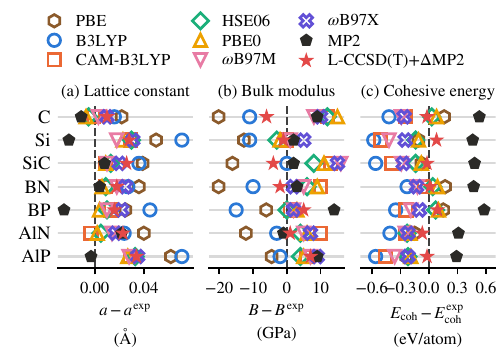}
    \caption{Errors in the lattice constant, bulk modulus, and cohesive energy relative to experiment~\cite{schimka2011improved,zhang2018performance}. The MP2 and L-CCSD(T)+$\Delta$MP2 results are from Ref.~\cite{yu2026correlation}.}
    \label{fig:7-semi-error}
\end{figure}

\paragraph*{Covalent semiconductors.}
For seven semiconductors (C, Si, SiC, BN, BP, AlN, and AlP), \cref{fig:7-semi-error} compares $a_0$, $B_0$, and $E_{\mathrm{coh}}$ with zero-point-corrected experimental values~\cite{schimka2011improved,zhang2018performance} (full data in Tables~S3--S5 of the SM~\cite{SM}); we quote MAEs and mean absolute relative errors (MAREs) in parentheses.
All-electron MP2 and MP2-corrected local coupled-cluster results obtained with the same basis sets~\cite{yu2026correlation} serve as a correlated wavefunction baseline~\cite{marsman2009second,gruneis2010second,goldzak2022accurate}.
PBE0 and HSE06 are balanced across all three properties and match or outperform L-CCSD+$\Delta$MP2, whose MAEs are $0.015~\text{\AA}$ ($0.3\%$), $8~\text{GPa}$ ($4.1\%$), and $0.16~\text{eV/atom}$ ($2.8\%$) for $a_0$, $B_0$, and $E_{\mathrm{coh}}$, respectively.
Only with perturbative triples does L-CCSD(T)+$\Delta$MP2 surpass every hybrid for $B_0$ ($3~\text{GPa}$, $2.1\%$) and $E_{\mathrm{coh}}$ ($0.04~\text{eV/atom}$, $0.8\%$), although it overestimates all seven lattice constants ($0.022~\text{\AA}$, $0.5\%$) and trails PBE0, CAM-B3LYP, HSE06, and $\omega$B97M for $a_0$.
MP2 predicts competitive lattice constants ($0.014~\text{\AA}$, $0.3\%$) and bulk moduli ($6~\text{GPa}$, $3.6\%$) but severely overbinds every solid ($0.45~\text{eV/atom}$, $7.8\%$).

All hybrids except B3LYP substantially improve $a_0$ over PBE ($0.040~\text{\AA}$, $0.9\%$) and HF ($0.040~\text{\AA}$, $0.8\%$).
PBE0 is the most accurate ($0.011~\text{\AA}$, $0.2\%$), closely followed by CAM-B3LYP ($0.013~\text{\AA}$, $0.3\%$), HSE06 ($0.015~\text{\AA}$, $0.3\%$), and $\omega$B97M ($0.015~\text{\AA}$, $0.3\%$), while $\omega$B97X is slightly less accurate ($0.023~\text{\AA}$, $0.5\%$).
B3LYP overestimates $a_0$ for every solid ($0.041~\text{\AA}$, $0.9\%$), as found earlier~\cite{paier2007does,pernot2015prediction}; raising the long-range exact-exchange fraction from $20\%$ in B3LYP to $65\%$ in CAM-B3LYP (\cref{tab:hybrid-exchange-fractions}) reduces this MAE more than threefold.
For $B_0$, all hybrids ($5\text{--}8~\text{GPa}$) outperform PBE ($13~\text{GPa}$, $6.3\%$) and HF ($20~\text{GPa}$, $8.3\%$).
HSE06 is the most accurate ($5~\text{GPa}$, $2.4\%$), followed by $\omega$B97M ($6~\text{GPa}$, $3.2\%$) and PBE0 ($7~\text{GPa}$, $3.2\%$), whereas $\omega$B97X ($7~\text{GPa}$, $4.0\%$) and B3LYP ($8~\text{GPa}$, $4.1\%$) show larger relative errors for the softer solids AlP, Si, and BP.
Compared with PBE0, the screening in HSE06 softens the lattice by $1\text{--}3~\text{GPa}$ for all seven solids, reducing the $B_0$ error at a slight cost in $a_0$, in agreement with earlier HSE06 benchmarks~\cite{schimka2011improved,zhang2018performance}.
PBE and B3LYP, which contain $0\%$ and $20\%$ exact exchange, respectively, are the only functionals that tend to underestimate $B_0$; all other hybrids, which include larger exact-exchange fractions at short or long range, tend to overestimate it.

The functionals differ most for $E_{\mathrm{coh}}$.
PBE is already decent ($0.15~\text{eV/atom}$, $2.7\%$), and PBE0 ($0.12~\text{eV/atom}$, $2.2\%$) and HSE06 ($0.12~\text{eV/atom}$, $2.3\%$) improve on it only modestly while preserving its error signs for all seven solids, confirming that neither $25\%$ exact exchange nor its screening substantially alters covalent cohesion~\cite{paier2006screened}.
The other four hybrids underbind every solid and are worse than PBE.
B3LYP binds weakest ($0.45~\text{eV/atom}$, $8.1\%$), consistent with the failure of its LYP correlation~\cite{lee1988development} to recover the homogeneous electron gas limit, which particularly affects itinerant, free-electron-like valence electrons~\cite{paier2007does}; CAM-B3LYP reduces this underbinding ($0.31~\text{eV/atom}$, $5.8\%$) through long-range exact exchange but retains the LYP deficiency.
$\omega$B97X ($0.21~\text{eV/atom}$, $3.7\%$) and $\omega$B97M ($0.27~\text{eV/atom}$, $5.0\%$), which combine semilocal ingredients parameterized on molecular data with $100\%$ long-range exact exchange, also underbind all seven solids despite accurate structures.
PBE0 and HSE06 are thus the most accurate hybrids overall for these covalent solids.

\paragraph*{Molecular crystals.}
Molecular crystals, held together by hydrogen bonding, electrostatics, and dispersion, are central to pharmaceuticals, organic semiconductors, and other functional materials~\cite{beran2016modeling,della2024accurate}.
Their lattice energies have been computed with MP2~\cite{maschio2010periodic,wen2011accurate,liang2023can}, the random-phase approximation~\cite{lu2009ab,klimes2016lattice}, coupled-cluster theory~\cite{yang2014ab,cervinka2016ccsd,borca2023benchmark,shi2026efficient}, and DMC~\cite{zen2018fast,della2024accurate}; the last two are highly accurate but costly.
Many dispersion-corrected functionals have been benchmarked on the X23 set~\cite{beran2016modeling,nyman2016modelling,della2025accurate}, whose reference values are derived from sublimation enthalpies~\cite{reilly2013understanding,dolgonos2019revised}, whereas RSHs have been applied mainly to individual crystals~\cite{rettig2023even,lee2022faster}.
We pair each method with the D4 dispersion correction, which uses atomic-charge-dependent dispersion coefficients, includes three-body Axilrod--Teller--Muto (ATM) terms~\cite{axilrod1943interaction,muto1943force}, and is parameterized for all methods considered here~\cite{caldeweyher2019generally,najibi2020dft}.
As the reference, we use the DMC values of $E_{\mathrm{lat}}$~\cite{della2024accurate}, computed at the same geometries, so that the comparison is free of the thermal and vibrational corrections needed to derive lattice energies from sublimation enthalpies.

\begin{figure}
    \centering
    \includegraphics[width=0.99\linewidth]{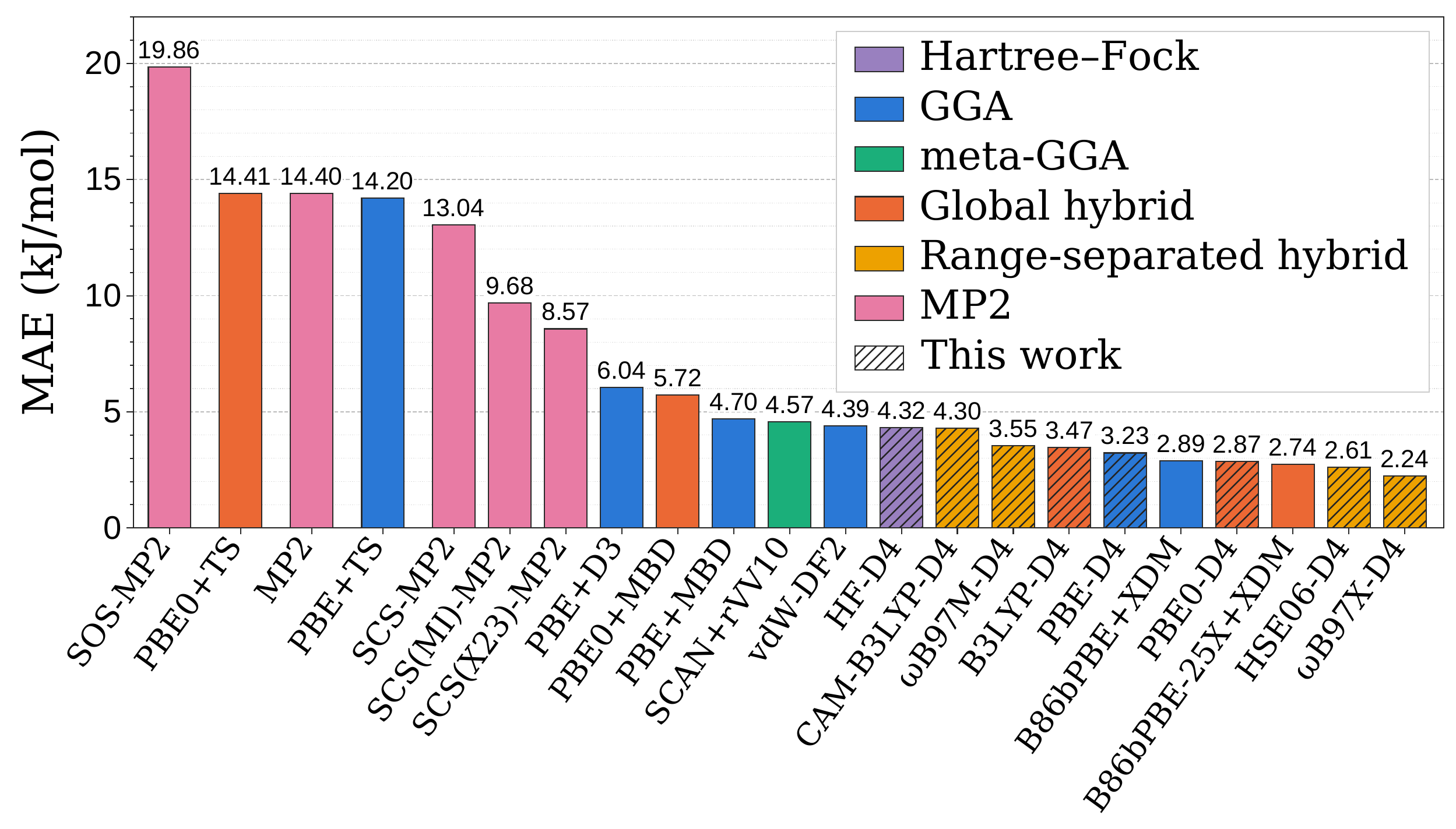}
    \caption{MAEs of X23 $E_{\mathrm{lat}}$ relative to DMC~\cite{della2024accurate}. Hatched bars denote this work; the other DFT values, including those of the XDM-corrected B86bPBE functionals~\cite{price2023xdm}, are from Ref.~\cite{della2025accurate}, and the MP2 values are from Ref.~\cite{liang2023can}.}
    \label{fig:x23-mae}
\end{figure}

$\omega$B97X-D4 achieves the lowest MAE in \cref{fig:x23-mae} ($2.2$~kJ/mol) and, together with HSE06-D4 ($2.6$~kJ/mol), is one of only two functionals that outperform B86bPBE-25X+XDM ($2.7$~kJ/mol), the most accurate functional in earlier X23 benchmarks~\cite{price2023xdm,della2025accurate}.
The five lowest MAEs, including those of $\omega$B97X-D4, HSE06-D4, and PBE0-D4, are all below the $3.1$~kJ/mol MAE of LNO-MBE-CCSD(T) relative to DMC~\cite{shi2026efficient}; these hybrids thus agree with DMC as closely as the best available coupled-cluster results do.

More broadly, climbing the hierarchy of electronic structure theory, from HF and semilocal DFT to hybrids and MP2, does not monotonically improve $E_{\mathrm{lat}}$, primarily because the accuracy is dominated by the treatment of dispersion.
Even HF-D4 ($4.3$~kJ/mol) outperforms MP2 ($14.4$~kJ/mol) and its spin-component-scaled variants, including the X23-fitted SCS(X23)-MP2 ($8.6$~kJ/mol)~\cite{liang2023can}, and matches or outperforms functionals with older dispersion treatments, namely vdW-DF2~\cite{lee2010higher}, SCAN+rVV10~\cite{sun2015strongly,sabatini2013nonlocal,peng2016versatile}, PBE+MBD and PBE0+MBD~\cite{tkatchenko2012accurate,ambrosetti2014long}, and PBE+D3~\cite{grimme2010consistent} ($4.4$--$6.0$~kJ/mol).
Within DFT, too, the dispersion treatment outweighs the rung of the functional: for a fixed functional, upgrading the dispersion correction lowers the MAE from $14.2$ (PBE+TS~\cite{tkatchenko2009accurate}) to $6.0$ (PBE+D3), $4.7$ (PBE+MBD), and $3.2$~kJ/mol (PBE-D4), and from $14.4$ (PBE0+TS) and $5.7$ (PBE0+MBD) to $2.9$~kJ/mol (PBE0-D4).
With an appropriate dispersion correction, adding exact exchange yields consistent but modest gains, from PBE-D4 ($3.2$) to PBE0-D4 ($2.9$) and HSE06-D4 ($2.6$~kJ/mol), and from B86bPBE+XDM~\cite{becke1986large,becke2007exchange,otero2012van} ($2.9$) to B86bPBE-25X+XDM ($2.7$~kJ/mol).
Higher-rung hybrids, however, offer no guarantee: the meta-GGA RSH $\omega$B97M-D4 ($3.5$~kJ/mol) is worse than PBE-D4, and replacing the global exchange of B3LYP-D4 ($3.5$~kJ/mol) with the range-separated exchange of CAM-B3LYP-D4 ($4.3$~kJ/mol) even degrades the MAE.

To quantify how much of the binding D4 supplies, we evaluate $(E_{\mathrm{total}} - E_{\mathrm{base}}) / E_{\mathrm{total}}$ for each crystal, where $E_{\mathrm{base}}$ and $E_{\mathrm{total}}$ are the values of $E_{\mathrm{lat}}$ without and with D4 (Tables~S6 and S7 in the SM~\cite{SM}), and group the errors by the dominant intermolecular interaction (\cref{tab:x23-d4-mae-by-interaction} and \cref{fig:HF-WB97X}).
For the ten dispersion-dominated crystals, D4 supplies on average more than $80\%$ of the binding for all DFT functionals, leaving little room for the base functional to matter: six of the seven are virtually tied ($2.7$--$2.9$~kJ/mol), and only B3LYP-D4 lags behind ($3.7$~kJ/mol), owing to its overbinding of the aromatic hydrocarbons anthracene, benzene, and naphthalene.
For the nine hydrogen-bonded and four mixed crystals, the base functional supplies roughly half of the binding, so D4 can no longer mask differences between the base functionals, and the MAEs spread over $2.1$--$5.2$ and $0.3$--$6.1$~kJ/mol, respectively.
The overall X23 accuracy of D4-corrected hybrids is thus dictated mainly by how well the base functional describes hydrogen-bonded and mixed crystals.
For our best performer, $\omega$B97X-D4 [\cref{fig:HF-WB97X}(b)], the largest error ($5.7$~kJ/mol, anthracene) is well below the maximum errors of $8.4$--$11.9$~kJ/mol of all other methods tested here, 18 of the 23 crystals are within chemical accuracy, and all four mixed crystals are within $1$~kJ/mol.
Its overbinding of the three aromatic hydrocarbons ($5.0$--$5.7$~kJ/mol) mirrors that of benzene with rVV10-corrected $\omega$B97X and $\omega$B97M~\cite{rettig2023even}.
Because this overbinding persists even though D4 includes the three-body ATM term, it is unlikely to stem solely from missing many-body dispersion, as previously suggested~\cite{rettig2023even}.

\begin{table}[htbp]
    \centering
    \caption{MAEs (kJ/mol) of D4-corrected X23 $E_{\mathrm{lat}}$ relative to DMC~\cite{della2024accurate}, grouped by the dominant intermolecular interaction. Parentheses give the mean percentage of $E_{\mathrm{lat}}$ supplied by D4 (Table~S8 in the SM~\cite{SM}).}
    \label{tab:x23-d4-mae-by-interaction}
    \small
    \setlength{\tabcolsep}{2pt}
    \resizebox{\columnwidth}{!}{%
    \begin{tabular}{@{}lcccc@{}}
        \hline
        & Dispersion & H-bond & Mixed & All \\
        \hline
        HF-D4           & 4.36 (126\%)          & 4.55 (70\%)          & 3.71 (80\%)          & 4.32 (96\%) \\
        PBE-D4          & 2.85 (86\%)           & 3.88 (39\%)          & 2.71 (46\%)          & 3.23 (61\%) \\
        PBE0-D4         & 2.94 (84\%)           & 3.07 (38\%)          & 2.29 (45\%)          & 2.87 (59\%) \\
        HSE06-D4        & \textbf{2.69} (83\%)  & 2.89 (37\%)          & 1.76 (44\%)          & 2.61 (58\%) \\
        B3LYP-D4        & 3.74 (111\%)          & \textbf{2.13} (54\%) & 5.79 (62\%)          & 3.47 (80\%) \\
        CAM-B3LYP-D4    & 2.81 (85\%)           & 5.15 (38\%)          & 6.09 (47\%)          & 4.30 (60\%) \\
        $\omega$B97X-D4 & 2.88 (86\%)           & 2.37 (44\%)          & \textbf{0.32} (50\%) & \textbf{2.24} (63\%) \\
        $\omega$B97M-D4 & 2.94 (89\%)           & 4.72 (45\%)          & 2.42 (51\%)          & 3.55 (65\%) \\
        \hline
    \end{tabular}}
\end{table}

\paragraph*{Discussion.}
Taken together (\cref{fig:transferability}), HSE06 and PBE0 transfer best across covalent and molecular crystals, whereas $\omega$B97X excels for molecular crystals but underbinds the semiconductors, and CAM-B3LYP yields accurate semiconductor structures but the largest X23 error among the hybrids.
Rankings of hybrids established for molecules or for one class of solids therefore do not carry over to others, and none of the hybrids tested here combines the accuracy of L-CCSD(T)+$\Delta$MP2 for covalent cohesion with that of $\omega$B97X-D4 for molecular crystals.
Numerically converged all-electron benchmarks across both classes, which the long-range sTC kernel makes affordable, are thus essential for developing and selecting hybrid functionals for solids.

Beyond the global hybrids and RSHs considered here, the $v^{\text{RSH}}_{\stc}$ kernel applies wherever exact exchange with the full or long-range Coulomb kernel appears, including double hybrids~\cite{grimme2006semiempirical,goerigk2014double,sansone2015range}, excited-state methods~\cite{hehn2022excited,ji2026real,guan2026bethe}, and periodic correlation theories~\cite{mcclain2017gaussian,gruber2018applying,usvyat2018periodic,ye2024periodic,ye2026wavefunction}.
It also makes all-electron hybrid benchmarks affordable for larger sets of molecular crystals and for molecular adsorption on surfaces~\cite{schimka2010accurate,sauer2019ab,ye2024adsorption}.
Our benchmarks are limited to three-dimensional gapped solids; metals, whose density matrices decay only algebraically, require further study.

\begin{acknowledgments}
This work is supported by the National Science Foundation under Grant No.~CHE-2543461.
G.Y.~thanks Aamy Bakry for helpful discussions.
We acknowledge computing resources provided by the Division of Information Technology at the University of Maryland, College Park.
\end{acknowledgments}

\bibliographystyle{apsrev4-2}
\bibliography{ref}

\section*{End Matter}
\appendix
\crefalias{section}{appendix}
\setcounter{secnumdepth}{1}

\section{Long-range sTC kernel}
\label{appendix:kernel}
\begin{figure}
    \centering
    \includegraphics[width=0.49\linewidth]{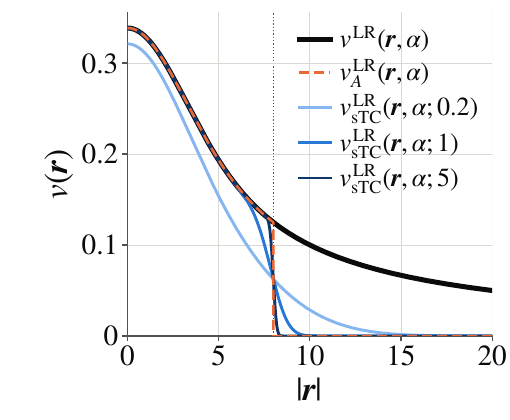}\hfill
    \includegraphics[width=0.49\linewidth]{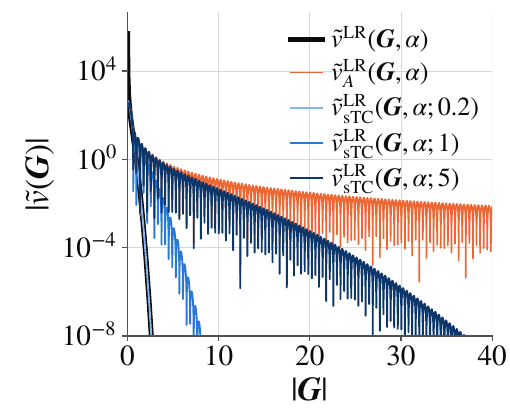}
    \caption{The long-range Coulomb kernel $v^{\lr}(\bm{r},\alpha)$, its truncated counterpart $v^{\lr}_A(\bm{r},\alpha)$, and the long-range sTC kernel $v^{\lr}_{\stc}(\bm{r},\alpha;\omega)$ for several values of $\omega$ in real space (left) and their Fourier transforms (right), with $\alpha = 0.3$~Bohr$^{-1}$ as in $\omega$B97X.}
    \label{fig:lr-stc}
\end{figure}

For Bloch orbitals $\mu_{\bm{k}}(\bm{r}) = \sum_{\bm{R}} e^{\imath\bm{k}\cdot\bm{R}}\mu(\bm{r}+\bm{R})$ built from atomic orbitals $\mu$, where $\bm{R}$ runs over lattice vectors, the exchange matrix $K^{\bm{k}}_{\mu\nu} = \sum_{\bm{k}',\lambda\sigma}(\mu_{\bm{k}}\lambda_{\bm{k}'}|\sigma_{\bm{k}'}\nu_{\bm{k}})_v P^{\bm{k}'}_{\lambda\sigma}$, with $P$ the density matrix, requires the integrals
\begin{equation}\label{eqn:reciprocal-eri}
\begin{split}
(\mu_{\bm{k}}\lambda_{\bm{k}'}|\sigma_{\bm{k}'}\nu_{\bm{k}})_v = \frac{1}{|\Omega|}\sum_{\bm{G}} {}&\rho^{\bm{k}\bm{k}'}_{\mu\lambda}(\bm{G})\,\rho^{\bm{k}'\bm{k}}_{\sigma\nu}(-\bm{G})\\
&\times\tilde{v}(\bm{G}+\bm{k}-\bm{k}'),
\end{split}
\end{equation}
where $\rho^{\bm{k}\bm{k}'}_{\mu\lambda}(\bm{G})$ are the plane-wave expansion coefficients of the orbital-pair density $\mu^{*}_{\bm{k}}(\bm{r})\lambda_{\bm{k}'}(\bm{r})$ and $|\Omega|$ is the volume of the BvK supercell.
Applying \cref{eqn:smoothing} to $v^{\lr}$ gives
\begin{equation}\label{eqn:lr-stc-real}
v^{\lr}_{\stc}(\bm{r},\alpha;\omega) = v^{\lr}(\bm{r},\alpha) - \left[g_{\omega}*\left(v^{\lr}-v^{\lr}_{A}\right)\right](\bm{r},\alpha).
\end{equation}
With $\tilde{v}^{\lr}(\bm{q},\alpha) = (4\pi/|\bm{q}|^2)\,e^{-|\bm{q}|^2/4\alpha^2}$ and $\tilde{g}_{\omega}(\bm{q}) = e^{-|\bm{q}|^2/4\omega^2}$, the convolution theorem yields \cref{eqn:lr-stc-recip}, in which only $\tilde{v}^{\lr}_{A}$ must be computed numerically, by the fast-Fourier-transform algorithm of Ref.~\cite{sundararaman2013regularization}.
\Cref{fig:lr-stc} compares the three kernels.
In real space, $v^{\lr}_{\stc}$ follows $v^{\lr}_A$ inside the truncation boundary and decays smoothly to zero outside it over a width of order $\omega^{-1}$, approaching $v^{\lr}_A$ as $\omega$ increases.
In reciprocal space, the discontinuity of $v^{\lr}_A$ produces slowly decaying, oscillatory Fourier components, whereas those of $v^{\lr}_{\stc}$ decay exponentially, the faster the smaller $\omega$ is.
The choice $\omega R_{\text{in}} = 5$ (\cref{appendix:computation-detail}) balances fidelity to the truncated kernel against the number of plane waves required.

\section{Computational details}
\label{appendix:computation-detail}
We implemented the sTC-based hybrid DFT in a development version of PySCF~\cite{sun2018pyscf,sun2020recent,sun2026python}.
All calculations are all-electron and use the range-separated density-fitting algorithm~\cite{ye2021fast,yang2026smoothed}.
For the semiconductors, we use the cc-pVXZ-s (X = D, T, Q) basis sets for periodic solids with the matching cc-pVXZ-s-FIT auxiliary basis sets~\cite{yu2026correlation}, which are also those of the MP2 and local coupled-cluster calculations that we compare against~\cite{yu2026correlation}.
For the molecular crystals, we use the cc-pVXZ basis sets~\cite{dunning1989gaussian,woon1993gaussian} with the cc-pVXZ-JKFIT auxiliary basis sets~\cite{weigend2002fully}.
We set $\omega R_{\text{in}} = 5$ in \cref{eqn:rsh-stc}, where $R_{\text{in}}$ is the shortest distance from the origin to the truncation boundary, a choice shown to be sufficient in Ref.~\cite{yang2026smoothed}.
\Cref{tab:hybrid-exchange-fractions} lists the exact-exchange fractions and range-separation parameters; $\omega$B97X and $\omega$B97M denote $\omega$B97X-V~\cite{mardirossian2014omegab97xv} and $\omega$B97M-V~\cite{mardirossian2016omegab97mv} without their VV10 nonlocal correlation~\cite{vydrov2010nonlocal}, which avoids double counting dispersion when the D4 correction~\cite{caldeweyher2019generally,caldeweyher2020extension} is added~\cite{najibi2020dft}.
The semilocal XC contributions are evaluated on atom-centered Becke grids with PySCF's level-7 quadrature.
For the semiconductors, $a_0$ and $B_0$ are obtained by fitting the Birch--Murnaghan equation of state~\cite{birch1947finite} to energies at seven volumes uniformly spanning 0.94 to 1.06 times the experimental cell volume.
For X23, the crystal and gas-phase geometries are taken from Ref.~\cite{della2024accurate}; the same geometries were used in the LNO-MBE-CCSD(T) calculations of Ref.~\cite{shi2026efficient}, so that our results and both high-level references are directly comparable.

\begin{table}[htbp]
\centering
\caption{Short-range ($c_{\mathrm{SR}}$) and long-range ($c_{\mathrm{LR}}$) exact-exchange fractions and range-separation parameter $\alpha$ of the hybrid functionals.}
\label{tab:hybrid-exchange-fractions}
\begin{tabular}{@{}lccc@{}}
\toprule
Functional & $c_{\mathrm{SR}}$ & $c_{\mathrm{LR}}$ & $\alpha$ (Bohr$^{-1}$) \\
\midrule
PBE0          & 0.250 & 0.250 & ---  \\
B3LYP         & 0.200 & 0.200 & ---  \\
HSE06         & 0.250 & 0.000 & 0.11 \\
CAM-B3LYP     & 0.190 & 0.650 & 0.33 \\
$\omega$B97X  & 0.167 & 1.000 & 0.30 \\
$\omega$B97M  & 0.150 & 1.000 & 0.30 \\
\bottomrule
\end{tabular}
\end{table}

We obtain energies at both the TDL and the CBS limit from calculations with the XZ basis sets as
\begin{equation}\label{eqn:tdl-cbs}
\begin{split}
    E(\text{TDL, CBS}) = &E(N_k, \text{ CBS}) +\\ &\left[E(\text{TDL, XZ}) - E(N_k, \text{ XZ})\right],
\end{split}
\end{equation}
where $E(N_k, \text{ CBS})$ is extrapolated from TZ and QZ energies as
\begin{equation}\label{eqn:nk-cbs}
    E(N_k, \text{ CBS})
    =
    \frac{e^{3\beta} E(N_k, \text{ TZ}) - e^{4\beta} E(N_k, \text{QZ})}{e^{3\beta} - e^{4\beta}}
\end{equation}
with $\beta = 1.54$~\cite{varandas2019cbs}.
For the semiconductors, we compute $E(4^3, \text{ CBS})$ from cc-pVTZ-s and cc-pVQZ-s energies on the $4\times 4 \times 4$ $\bm{k}$-mesh and obtain $E(\text{TDL}, \text{TZ})$ by fitting cc-pVTZ-s energies on the $3^3$, $4^3$, and $5^3$ $\bm{k}$-meshes to
\begin{equation}\label{eqn:tdl-basis}
    E(N_k) = E(\text{TDL}) + A\exp(-B N_k^{1/3}).
\end{equation}
For the molecular crystals, the cc-pVTZ and cc-pVQZ energies are computed on the coarse $\bm{k}$-meshes listed in \cref{tab:x23-kmeshes}, and we take the cc-pVDZ energy on the fine $\bm{k}$-mesh as $E(\text{TDL, DZ})$, which relies on the exponential convergence of sTC; the fine meshes converge the HF/MINAO finite-size error to within $0.2$~kJ/mol for all 23 crystals (Fig.~S1 in the SM~\cite{SM}).

\begin{table}[htbp]
\centering
\caption{Coarse and fine $\bm{k}$-meshes used in our sTC calculations of the X23 crystals, together with the $\bm{k}$-meshes used in the plane-wave calculations of Ref.~\cite{della2025accurate} (Ref.\ mesh). For succinic acid, Ref.~\cite{della2025accurate} used a $3\times3\times3$ mesh for an eight-molecule cell that is a $2\times1\times2$ supercell of the two-molecule cell used here; the equivalent mesh for our cell is listed.}
\label{tab:x23-kmeshes}
\small
\setlength{\tabcolsep}{3pt}
\begin{tabular}{@{}lccc@{}}
\toprule
System & Coarse mesh & Fine mesh & Ref.\ mesh \\
\midrule
1,4-Cyclohexanedione   & $2\times2\times1$ & $3\times3\times3$ & $4\times4\times4$ \\
Acetic acid            & $1\times2\times2$ & $2\times4\times3$ & $2\times7\times5$ \\
Adamantane             & $1\times1\times1$ & $2\times2\times2$ & $4\times4\times3$ \\
Ammonia                & $2\times2\times2$ & $4\times4\times4$ & $5\times5\times5$ \\
Anthracene             & $1\times2\times1$ & $2\times2\times2$ & $4\times4\times3$ \\
Benzene                & $1\times1\times1$ & $2\times2\times3$ & $4\times3\times4$ \\
Carbon dioxide         & $2\times2\times2$ & $4\times4\times4$ & $5\times5\times5$ \\
Cyanamide              & $1\times2\times1$ & $2\times3\times2$ & $4\times4\times3$ \\
Cytosine               & $1\times1\times2$ & $1\times2\times4$ & $2\times3\times7$ \\
Ethyl carbamate        & $2\times2\times1$ & $4\times3\times3$ & $6\times4\times4$ \\
Formamide              & $3\times1\times2$ & $6\times2\times3$ & $7\times3\times4$ \\
Imidazole              & $1\times2\times1$ & $3\times3\times2$ & $4\times5\times3$ \\
Naphthalene            & $1\times2\times1$ & $3\times3\times2$ & $4\times5\times4$ \\
Oxalic acid ($\alpha$) & $1\times1\times2$ & $3\times2\times3$ & $4\times3\times4$ \\
Oxalic acid ($\beta$)  & $2\times2\times2$ & $4\times3\times4$ & $6\times4\times5$ \\
Pyrazine               & $1\times2\times3$ & $2\times4\times5$ & $3\times5\times7$ \\
Pyrazole               & $1\times1\times1$ & $2\times1\times2$ & $3\times2\times4$ \\
Triazine               & $1\times1\times1$ & $2\times2\times2$ & $3\times3\times4$ \\
Trioxane               & $1\times1\times1$ & $2\times2\times2$ & $3\times3\times3$ \\
Uracil                 & $1\times1\times3$ & $2\times1\times4$ & $3\times2\times9$ \\
Urea                   & $2\times2\times3$ & $4\times4\times4$ & $5\times5\times6$ \\
Hexamine               & $2\times2\times2$ & $3\times3\times3$ & $5\times5\times5$ \\
Succinic acid          & $2\times1\times2$ & $3\times2\times4$ & $6\times3\times6$ \\
\bottomrule
\end{tabular}
\end{table}

The basis set superposition error (BSSE) in $E_{\mathrm{lat}}$ is corrected with a counterpoise scheme: for each $N_k$ and basis set,
\begin{equation}
\begin{split}
    E_{\text{lat}} = {}& E_{\text{Crystal}}/N_{\text{Mol}} - E_{\text{Mol}}^{\text{Gas}} \\
    &+ \left(E_{\text{Mol}}^{\text{Crystal}} - E_{\text{Mol+Ghost}}^{\text{Crystal}}\right),
\end{split}
\end{equation}
where $E_{\text{Crystal}}$ is the crystal energy per unit cell, $N_{\text{Mol}}$ is the number of molecules per unit cell, $E^{\text{Gas}}_{\text{Mol}}$ is the energy of the gas-phase molecule, and the term in parentheses is the energy difference of a single molecule in its crystal geometry without and with the ghost atoms of its surroundings.

\section{Finite-size tests}
\label{appendix:fse}
The calculations in \cref{fig:fse-ammonia-co2-pyrazine-succinic} use an even-tempered auxiliary basis with a progression factor of 2, and the reference TDL energies are extrapolated from Ewald energies.
For the cubic crystals, we use the isotropic form
\begin{equation}
\label{eqn:ewald-extrapolate}
    E(N_k) = E(\text{TDL}) + AN_k^{-1} + B N_k^{-2}
\end{equation}
on the $n^3$ $\bm{k}$-meshes with $n = 2$--$5$.
For the anisotropic crystals, whose Ewald finite-size errors depend on the shape of the $\bm{k}$-mesh, we instead use the shape-aware form
\begin{equation}
\label{eqn:shape-aware}
    E(N_k) = E(\text{TDL}) + \left(\frac{c_1}{n_1} + \frac{c_2}{n_2} + \frac{c_3}{n_3}\right)N_k^{-2/3},
\end{equation}
on the $2\times3\times5$, $2\times4\times5$, $3\times4\times5$, and $3\times4\times6$ $\bm{k}$-meshes for pyrazine and the $3\times2\times3$, $3\times2\times4$, $4\times2\times4$, and $4\times3\times4$ $\bm{k}$-meshes for succinic acid,
where $n_i$ is the number of $\bm{k}$-points along the $i$th reciprocal lattice vector and $N_k = n_1 n_2 n_3$.
Fitting the Ewald energies on the largest three of these $\bm{k}$-meshes to the isotropic \cref{eqn:ewald-extrapolate} instead shifts $E(\text{TDL})$ by 2--4~kJ/mol (dashed lines in \cref{fig:fse-ammonia-co2-pyrazine-succinic}).

\begin{table}[htbp]
\centering
\caption{Difference $\Delta$ (sTC minus Ewald, m$E_{\mathrm{h}}$) between the TDL $\omega$B97X/cc-pVDZ-s and HF/cc-pVDZ-s total energies of the semiconductors extrapolated from sTC and Ewald calculations.}
\label{tab:sc7-tdl}
\footnotesize
\setlength{\tabcolsep}{2.5pt}
\begin{tabular}{@{}lccccccc@{}}
\toprule
 & BN & BP & AlN & AlP & C & Si & SiC \\
\midrule
$\omega$B97X & $-0.055$ & $+0.008$ & $-0.022$ & $-0.031$ & $-0.045$ & $+0.051$ & $-0.025$ \\
HF            & $-0.062$ & $-0.025$ & $-0.016$ & $-0.040$ & $-0.057$ & $+0.011$ & $-0.044$ \\
\bottomrule
\end{tabular}
\end{table}

For the semiconductors, \cref{tab:sc7-tdl} compares cc-pVDZ-s total energies at the TDL obtained by extrapolating Ewald energies on the $5^3$, $6^3$, and $7^3$ $\bm{k}$-meshes with \cref{eqn:ewald-extrapolate} and sTC energies with \cref{eqn:tdl-basis} on the $4^3$, $5^3$, and $6^3$ $\bm{k}$-meshes for both HF and $\omega$B97X;
the total energies are listed in Tables~S1 and S2 of the SM~\cite{SM}.

\end{document}


\title{Supplemental Material for ``Hybrid Functionals for Covalent and Molecular Crystals at the All-Electron Basis-Set and Thermodynamic Limits''}
\author{Gengzhi Yang}
\affiliation{\MarylandMath}
\affiliation{\MarylandQuICS}
\author{Hong-Zhou Ye}
\email{hzye@umd.edu}
\affiliation{\MarylandChemistry}
\affiliation{\MarylandIPST}
\date{\today}
\maketitle
\setcounter{secnumdepth}{1}

\section{Finite-size tests for the semiconductors}
\label{sec:fse}

\Cref{tab:sc7-ccpvdz-tdl,tab:sc7-ccpvdz-tdl-hf} list the TDL $\omega$B97X/cc-pVDZ-s and HF/cc-pVDZ-s total energies of the seven semiconductors extrapolated from Ewald and sTC calculations, as described in Appendix~\fakeref{C} of the main text; their differences are summarized in Table~\fakeref{IV} of the main text.

\begin{table}[htbp]
\centering
\caption{TDL $\omega$B97X/cc-pVDZ-s total energies of the seven semiconductors extrapolated from Ewald and sTC calculations, and their difference $\Delta$ (sTC minus Ewald).}
\label{tab:sc7-ccpvdz-tdl}
\small
\setlength{\tabcolsep}{4pt}
\begin{tabular}{@{}cccc@{}}
\hline
Crystal & Ewald ($E_{\mathrm{h}}$) & sTC ($E_{\mathrm{h}}$)
        & $\Delta$($\mathrm{m}E_{\mathrm{h}}$) \\
\hline
BN  & $-79.7769986$  & $-79.7770540$  & $-0.055$ \\
BP  & $-366.3135392$ & $-366.3135314$ & $+0.008$ \\
AlN & $-297.3941597$ & $-297.3941816$ & $-0.022$ \\
AlP & $-583.9415592$ & $-583.9415900$ & $-0.031$ \\
C   & $-76.2794003$  & $-76.2794452$  & $-0.045$ \\
Si  & $-579.0881979$ & $-579.0881465$ & $+0.051$ \\
SiC & $-327.7014667$ & $-327.7014913$ & $-0.025$ \\
\hline
\end{tabular}
\end{table}

\begin{table}[htbp]
\centering
\caption{Same as \cref{tab:sc7-ccpvdz-tdl}, but for HF.}
\label{tab:sc7-ccpvdz-tdl-hf}
\small
\setlength{\tabcolsep}{4pt}
\begin{tabular}{@{}cccc@{}}
\hline
Crystal & Ewald ($E_{\mathrm{h}}$) & sTC ($E_{\mathrm{h}}$)
        & $\Delta$ ($\mathrm{m}E_{\mathrm{h}}$) \\
\hline
BN  & $-79.2782526$  & $-79.2783142$  & $-0.062$ \\
BP  & $-365.4935176$ & $-365.4935423$ & $-0.025$ \\
AlN & $-296.5540151$ & $-296.5540311$ & $-0.016$ \\
AlP & $-582.7886595$ & $-582.7886991$ & $-0.040$ \\
C   & $-75.7706641$  & $-75.7707211$  & $-0.057$ \\
Si  & $-577.9324717$ & $-577.9324610$ & $+0.011$ \\
SiC & $-326.8700059$ & $-326.8700498$ & $-0.044$ \\
\hline
\end{tabular}
\end{table}

\section{Semiconductor properties and molecular-crystal data}
\label{sec:tables}

\Cref{tab:sc7_xc_alat,tab:sc7_xc_bulk,tab:sc7_xc_ecoh} list the lattice constants, bulk moduli, and cohesive energies at the TDL and CBS limit for C, Si, SiC, BN, BP, AlN, and AlP, computed with HF, PBE, B3LYP, CAM-B3LYP, HSE06, PBE0, $\omega$B97M, and $\omega$B97X.
\Cref{fig:hf-minao} shows the finite-size convergence of the HF/MINAO total energies of the X23 crystals, on which the coarse and fine $\bm{k}$-meshes in Table~\fakeref{III} of the main text are based.
The lattice energies $E_{\mathrm{lat}}$ of the X23 crystals without and with the D4 correction are given in \cref{tab:x23-cohesive-energies-no-d4,tab:x23-d4-lattice-energies}, respectively, and the percentage of $E_{\mathrm{lat}}$ supplied by D4 is given in \cref{tab:x23-d4-binding-fraction}.

\begin{table*}[!tp]
    \noindent
    \begin{minipage}[t]{\dimexpr(\linewidth-\columnsep)/2\relax}
        \vspace{0pt}
        \centering

        \includegraphics[width=0.9\linewidth]{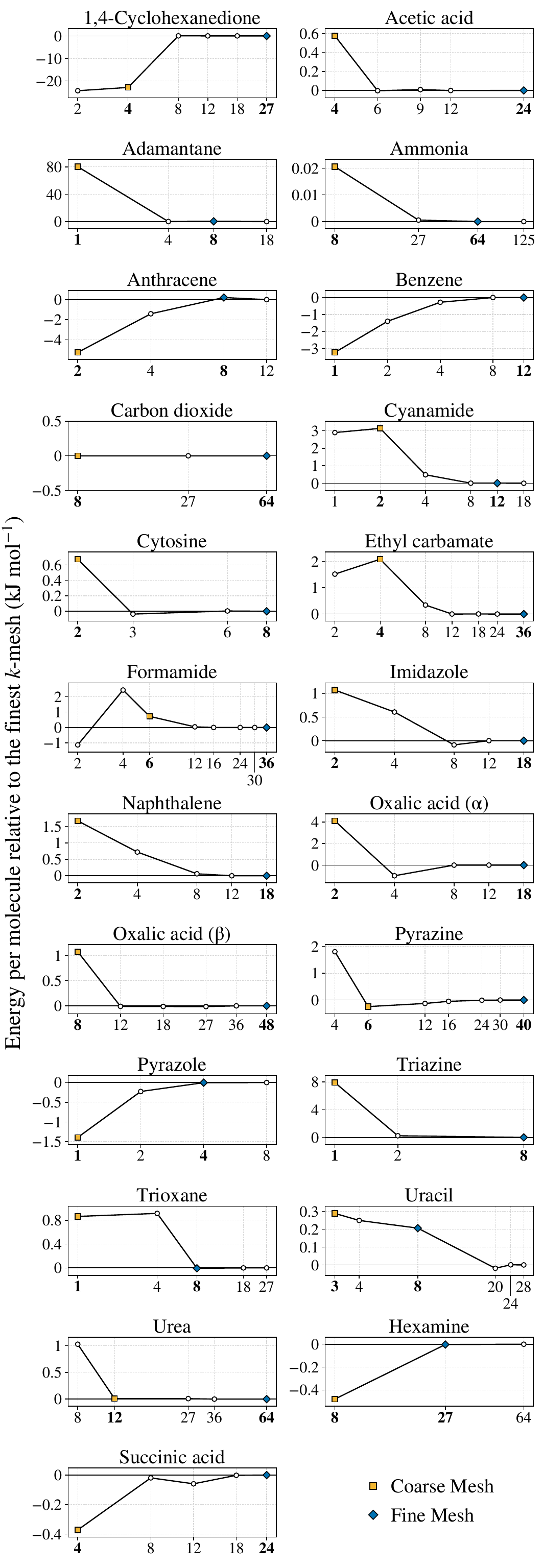}\par
        \captionof{figure}{Difference between the HF/MINAO total energy on each
            $\bm{k}$-mesh and that on the finest $\bm{k}$-mesh tested, for each of
            the 23 molecular crystals. The $x$-axis indicates
            the number of $\bm{k}$-points, and the $y$-axis is in kJ/mol. The
            coarse and fine meshes are those listed in
            Table~\fakeref{III} of the main text.}
        \label{fig:hf-minao}
    \end{minipage}\hfill%
    \begin{minipage}[t]{\dimexpr(\linewidth-\columnsep)/2\relax}
        \vspace{0pt}
        \centering
        \setlength{\tabcolsep}{2pt}
        \newcommand*{\scsevenheading}[2][2.2em]{%
            \makebox[#1][l]{\rotatebox{45}{#2}}}
        \caption{Predicted lattice constants. The MP2 and local coupled-cluster results are
            from Ref.~\cite{yu2026correlation}.
            The experimental values are taken from Ref.~\cite{schimka2011improved}.}
        \label{tab:sc7_xc_alat}
        \resizebox{\linewidth}{!}{%
            \begin{tabular}{@{}c *{12}{c}@{}}
                \toprule
                      & \multicolumn{12}{c}{Lattice constant (\AA)} \\
                \cmidrule{2-13}
                Solid & \scsevenheading{HF}
                      & \scsevenheading{PBE}
                      & \scsevenheading{B3LYP}
                      & \scsevenheading{CAM-B3LYP}
                      & \scsevenheading{HSE06}
                      & \scsevenheading{PBE0}
                      & \scsevenheading{$\omega$B97M}
                      & \scsevenheading{$\omega$B97X}
                      & \scsevenheading{MP2}
                      & \scsevenheading[3.25em]{\shortstack[l]{L-CCSD\\$+\Delta$MP2}}
                      & \scsevenheading[3.25em]{\shortstack[l]{L-CCSD(T)\\$+\Delta$MP2}}
                      & \scsevenheading{Expt.} \\
                \midrule
                C & 3.552 & 3.573 & 3.569 & 3.552 & 3.548 & 3.546 & 3.556 & 3.563 & 3.542 & 3.554 & 3.563 & 3.553 \\
                Si & 5.510 & 5.478 & 5.492 & 5.450 & 5.451 & 5.444 & 5.439 & 5.452 & 5.400 & 5.446 & 5.449 & 5.421 \\
                SiC & 4.371 & 4.385 & 4.382 & 4.355 & 4.359 & 4.355 & 4.356 & 4.366 & 4.354 & 4.362 & 4.372 & 4.346 \\
                BN & 3.600 & 3.626 & 3.619 & 3.601 & 3.601 & 3.598 & 3.610 & 3.617 & 3.596 & 3.601 & 3.610 & 3.592 \\
                BP & 4.590 & 4.556 & 4.570 & 4.538 & 4.535 & 4.529 & 4.535 & 4.547 & 4.500 & 4.536 & 4.541 & 4.525 \\
                AlN & 4.366 & 4.408 & 4.392 & 4.365 & 4.373 & 4.370 & 4.382 & 4.385 & 4.390 & 4.379 & 4.391 & 4.368 \\
                AlP & 5.543 & 5.511 & 5.522 & 5.480 & 5.484 & 5.478 & 5.479 & 5.486 & 5.448 & 5.482 & 5.485 & 5.451 \\
                \midrule
                MAE & 0.040 & 0.040 & 0.041 & 0.013 & 0.015 & 0.011 & 0.015 & 0.023 & 0.014 & 0.015 & 0.022 & $\cdots$ \\
                MARE (\%) & 0.8 & 0.9 & 0.9 & 0.3 & 0.3 & 0.2 & 0.3 & 0.5 & 0.3 & 0.3 & 0.5 & $\cdots$ \\
                \bottomrule
            \end{tabular}%
        }

        \par\medskip

        \caption{Predicted bulk moduli. The MP2 and local coupled-cluster results are
            from Ref.~\cite{yu2026correlation}.
            The experimental values are taken from Ref.~\cite{schimka2011improved},
            except for those of BN and BP, which are taken from Ref.~\cite{zhang2018performance}.}
        \label{tab:sc7_xc_bulk}
        \resizebox{\linewidth}{!}{%
            \begin{tabular}{@{}c *{12}{c}@{}}
                \toprule
                      & \multicolumn{12}{c}{Bulk modulus (GPa)} \\
                \cmidrule{2-13}
                Solid & \scsevenheading{HF}
                      & \scsevenheading{PBE}
                      & \scsevenheading{B3LYP}
                      & \scsevenheading{CAM-B3LYP}
                      & \scsevenheading{HSE06}
                      & \scsevenheading{PBE0}
                      & \scsevenheading{$\omega$B97M}
                      & \scsevenheading{$\omega$B97X}
                      & \scsevenheading{MP2}
                      & \scsevenheading[3.25em]{\shortstack[l]{L-CCSD\\$+\Delta$MP2}}
                      & \scsevenheading[3.25em]{\shortstack[l]{L-CCSD(T)\\$+\Delta$MP2}}
                      & \scsevenheading{Expt.} \\
                \midrule
                C & 497 & 433 & 444 & 467 & 467 & 470 & 463 & 465 & 464 & 466 & 449 & 455 \\
                Si & 106 & 89 & 90 & 101 & 98 & 99 & 102 & 106 & 103 & 103 & 100 & 101 \\
                SiC & 253 & 224& 229 & 242 & 237 & 240 & 245 & 244 & 231 & 233 & 225 & 229 \\
                BN & 429 & 370 & 384 & 404 & 400 & 403 & 399 & 396 & 397 & 405 & 392 & 394 \\
                BP & 162 & 154 & 153 & 169 & 168 & 171 & 170 & 170 & 182 & 178 & 173 & 168 \\
                AlN & 230 & 192 & 203 & 216 & 210 & 212 & 211 & 213 & 205 & 214 & 207 & 206 \\
                AlP & 95 & 83 & 85 & 93 & 91 & 92 & 94 & 96 & 96 & 96 & 94 & 87 \\
                \midrule
                MAE & 20 & 13 & 8 & 8 & 5 & 7 & 6 & 7 & 6 & 8 & 3 & $\cdots$ \\
                MARE (\%) & 8.3 & 6.3 & 4.1 & 3.4 & 2.4 & 3.2 & 3.2 & 4.0 & 3.6 & 4.1 & 2.1 & $\cdots$ \\
                \bottomrule
            \end{tabular}%
        }

        \par\medskip

        \caption{Predicted cohesive energies. The MP2 and local coupled-cluster results are
            from Ref.~\cite{yu2026correlation}.
            The experimental values are taken from Ref.~\cite{schimka2011improved}.}
        \label{tab:sc7_xc_ecoh}
        \resizebox{\linewidth}{!}{%
            \begin{tabular}{@{}c *{12}{c}@{}}
                \toprule
                      & \multicolumn{12}{c}{Cohesive energy (eV/atom)} \\
                \cmidrule{2-13}
                Solid & \scsevenheading{HF}
                      & \scsevenheading{PBE}
                      & \scsevenheading{B3LYP}
                      & \scsevenheading{CAM-B3LYP}
                      & \scsevenheading{HSE06}
                      & \scsevenheading{PBE0}
                      & \scsevenheading{$\omega$B97M}
                      & \scsevenheading{$\omega$B97X}
                      & \scsevenheading{MP2}
                      & \scsevenheading[3.25em]{\shortstack[l]{L-CCSD\\$+\Delta$MP2}}
                      & \scsevenheading[3.25em]{\shortstack[l]{L-CCSD(T)\\$+\Delta$MP2}}
                      & \scsevenheading{Expt.} \\
                \midrule
                C & 5.28 & 7.73 & 7.13 & 7.30 & 7.58 & 7.63 & 7.26 & 7.29 & 8.08 & 7.35 & 7.53 & 7.55 \\
                Si & 3.04 & 4.56 & 4.10 & 4.17 & 4.54 & 4.57 & 4.26 & 4.43 & 5.14 & 4.57 & 4.76 & 4.68 \\
                SiC & 4.52 & 6.40 & 5.92 & 6.09 & 6.34 & 6.40 & 6.19 & 6.21 & 6.96 & 6.29 & 6.46 & 6.48 \\
                BN & 4.72 & 6.95 & 6.53 & 6.71 & 6.80 & 6.85 & 6.64 & 6.63 & 7.23 & 6.62 & 6.77 & 6.76 \\
                BP & 3.40 & 5.27 & 4.79 & 4.90 & 5.21 & 5.24 & 4.95 & 5.04 & 5.72 & 5.05 & 5.23 & 5.14 \\
                AlN & 3.89 & 5.72 & 5.44 & 5.61 & 5.62 & 5.65 & 5.60 & 5.63 & 6.16 & 5.63 & 5.78 & 5.85 \\
                AlP & 2.74 & 4.10 & 3.76 & 3.86 & 4.10 & 4.13 & 3.96 & 4.10 & 4.61 & 4.14 & 4.30 & 4.32 \\
                \midrule
                MAE & 1.89 & 0.15 & 0.45 & 0.31 & 0.12 & 0.12 & 0.27 & 0.21 & 0.45 & 0.16 & 0.04 & $\cdots$ \\
                MARE (\%) & 32.8 & 2.7 & 8.1 & 5.8 & 2.3 & 2.2 & 5.0 & 3.7 & 7.8 & 2.8 & 0.8 & $\cdots$ \\
                \bottomrule
            \end{tabular}%
        }
    \end{minipage}
\end{table*}

\begin{table*}[htbp]
\centering
\caption{X23 lattice energies $E_{\mathrm{lat}}$ (kJ/mol) without dispersion correction. The final column gives the plane-wave HF values reported in Ref.~\cite{shi2026efficient}.}
\label{tab:x23-cohesive-energies-no-d4}
\small
\setlength{\tabcolsep}{3pt}
\begin{tabular}{@{}c*{9}{c}@{}}
\hline
System & PBE & PBE0 & HSE06 & B3LYP & CAM-B3LYP & $\omega$B97X & $\omega$B97M & HF & HF (plane-wave) \\
\hline
1,4-Cyclohexanedione   & -26.80 & -28.61 & -29.43 & -10.94 & -32.53 & -27.08 & -24.72 &  -1.91 &  -3.2 \\
Acetic acid            & -42.17 & -42.59 & -43.57 & -30.79 & -45.76 & -37.34 & -34.91 & -17.37 & -17.4 \\
Adamantane             &   4.93 &   5.96 &   5.91 &  27.11 &   7.27 &   6.17 &   9.70 &  41.13 &  41.5 \\
Ammonia                & -27.98 & -26.55 & -27.38 & -19.45 & -26.28 & -22.54 & -21.92 &  -8.84 &  -9.1 \\
Anthracene             &   4.85 &   0.95 &   0.82 &  35.54 &   6.40 &   1.47 &   2.36 &  54.52 &  54.9 \\
Benzene                &  -3.35 &  -4.33 &  -4.64 &  13.21 &  -1.59 &  -3.81 &  -2.08 &  22.10 &  22.9 \\
Carbon dioxide         &  -6.80 &  -8.25 &  -8.66 &  -2.61 & -12.35 &  -8.60 &  -6.82 &  -3.34 &  -3.5 \\
Cyanamide              & -62.40 & -61.23 & -62.41 & -49.37 & -61.20 & -52.83 & -52.00 & -29.68 & -29.9 \\
Cytosine               & -92.45 & -94.53 & -96.02 & -72.73 & -96.31 & -85.77 & -84.23 & -47.73 & -48.0 \\
Ethyl carbamate        & -44.57 & -44.30 & -45.58 & -30.29 & -46.59 & -39.71 & -37.40 & -17.19 & -17.4 \\
Formamide              & -54.44 & -54.76 & -55.90 & -44.40 & -57.08 & -49.38 & -47.78 & -30.25 & -30.4 \\
Imidazole              & -49.90 & -49.41 & -50.14 & -33.74 & -47.86 & -43.94 & -41.78 & -14.23 & -14.3 \\
Naphthalene            &   4.27 &   1.33 &   0.71 &  28.47 &   5.67 &   1.96 &   2.67 &  43.30 &  43.7 \\
Oxalic acid ($\alpha$) & -47.70 & -51.84 & -53.76 & -41.87 & -63.70 & -48.55 & -46.61 & -34.02 & -35.3 \\
Oxalic acid ($\beta$)  & -53.19 & -54.69 & -56.44 & -43.71 & -64.60 & -49.69 & -46.34 & -27.87 & -28.2 \\
Pyrazine               & -15.89 & -15.42 & -16.22 &  -0.56 & -14.88 & -12.95 & -10.91 &  14.19 &  14.5 \\
Pyrazole               & -37.95 & -38.00 & -38.68 & -22.01 & -36.63 & -32.82 & -31.49 &  -4.00 &  -3.9 \\
Triazine               & -15.51 & -15.64 & -16.13 &  -2.80 & -16.11 & -14.97 & -12.09 &   2.46 &   2.4 \\
Trioxane               & -16.15 & -15.65 & -16.40 &  -5.03 & -20.69 & -16.12 & -13.17 &   6.03 &   6.2 \\
Uracil                 & -76.80 & -78.54 & -79.99 & -60.56 & -81.93 & -69.63 & -68.24 & -38.50 & -38.6 \\
Urea                   & -72.04 & -74.26 & -76.07 & -62.02 & -78.81 & -66.36 & -65.64 & -44.73 & -45.6 \\
Hexamine               & -12.37 & -15.38 & -16.16 &   6.67 & -14.88 & -13.44 & -11.62 &  18.08 &  18.0 \\
Succinic acid          & -70.32 & -72.22 & -73.52 & -50.68 & -77.72 & -61.40 & -57.31 & -22.36 & -22.7 \\
\hline
\end{tabular}
\end{table*}

\begin{table*}[htbp]
\centering
\caption{
X23 lattice energies $E_{\mathrm{lat}}$ (kJ/mol) with the D4 dispersion correction. The final column gives the DMC values reported in Ref.~\cite{della2024accurate}. The final row gives the
MAE against DMC over all 23 crystals.}
\label{tab:x23-d4-lattice-energies}
\small
\setlength{\tabcolsep}{3pt}
\begin{tabular}{@{}c*{9}{c}@{}}
\hline
System & PBE & PBE0 & HSE06 & B3LYP & CAM-B3LYP & $\omega$B97X & $\omega$B97M & HF & DMC \\
\hline
1,4-Cyclohexanedione   &  -84.28 &  -84.60 &  -83.66 &  -89.92 &  -91.91 &  -88.65 &  -86.19 &  -96.66 &  -88.333 \\
Acetic acid            &  -73.09 &  -72.47 &  -72.41 &  -73.58 &  -77.29 &  -71.15 &  -68.58 &  -70.44 &  -71.709 \\
Adamantane             &  -63.62 &  -61.85 &  -60.17 &  -63.83 &  -64.80 &  -63.35 &  -63.87 &  -61.84 &  -61.016 \\
Ammonia                &  -40.78 &  -38.71 &  -39.04 &  -37.25 &  -38.96 &  -36.94 &  -36.60 &  -32.29 &  -38.198 \\
Anthracene             & -100.87 & -103.85 & -101.21 & -109.99 & -106.15 & -105.93 & -105.51 & -106.82 & -100.216 \\
Benzene                &  -51.95 &  -52.08 &  -51.01 &  -53.52 &  -52.56 &  -54.76 &  -52.75 &  -54.18 &  -49.789 \\
Carbon dioxide         &  -25.75 &  -26.28 &  -25.97 &  -29.53 &  -31.31 &  -30.51 &  -27.32 &  -38.11 &  -29.368 \\
Cyanamide              &  -90.46 &  -88.12 &  -88.28 &  -89.00 &  -89.56 &  -84.52 &  -82.11 &  -79.72 &  -83.599 \\
Cytosine               & -159.02 & -159.41 & -158.82 & -165.08 & -165.27 & -157.04 & -154.31 & -157.53 & -156.220 \\
Ethyl carbamate        &  -84.90 &  -83.60 &  -83.65 &  -85.19 &  -88.16 &  -82.66 &  -80.92 &  -82.87 &  -84.237 \\
Formamide              &  -80.84 &  -80.14 &  -80.34 &  -81.19 &  -83.81 &  -78.66 &  -76.57 &  -76.45 &  -80.952 \\
Imidazole              &  -91.55 &  -90.14 &  -89.62 &  -91.08 &  -91.19 &  -88.42 &  -85.60 &  -81.95 &  -88.203 \\
Naphthalene            &  -75.71 &  -77.59 &  -76.02 &  -81.82 &  -78.85 &  -80.62 &  -79.56 &  -81.13 &  -75.496 \\
Oxalic acid ($\alpha$) &  -91.45 &  -93.84 &  -94.21 & -103.23 & -107.98 &  -97.94 &  -94.22 & -112.68 & -102.630 \\
Oxalic acid ($\beta$)  &  -96.79 &  -96.47 &  -96.65 & -104.98 & -108.61 &  -99.04 &  -93.96 & -106.72 & -102.299 \\
Pyrazine               &  -64.01 &  -62.59 &  -61.98 &  -66.88 &  -65.16 &  -63.69 &  -60.79 &  -61.99 &  -61.074 \\
Pyrazole               &  -79.20 &  -78.23 &  -77.65 &  -79.02 &  -79.40 &  -77.37 &  -75.19 &  -72.63 &  -77.320 \\
Triazine               &  -59.58 &  -58.98 &  -58.23 &  -63.06 &  -62.35 &  -60.92 &  -57.76 &  -65.85 &  -60.479 \\
Trioxane               &  -56.80 &  -55.36 &  -54.90 &  -60.19 &  -62.73 &  -59.01 &  -57.05 &  -59.45 &  -62.136 \\
Uracil                 & -137.08 & -137.38 & -136.97 & -143.98 & -144.50 & -134.07 & -131.24 & -136.87 & -134.267 \\
Urea                   & -104.91 & -105.93 & -106.62 & -107.50 & -112.18 & -102.95 & -101.82 & -103.01 & -108.534 \\
Hexamine               &  -80.12 &  -82.29 &  -81.33 &  -83.52 &  -85.96 &  -83.15 &  -84.21 &  -86.04 &  -86.186 \\
Succinic acid          & -128.14 & -128.31 & -127.74 & -130.63 & -137.09 & -123.97 & -120.07 & -121.13 & -125.160 \\
\hline
MAE &   3.229 &   2.874 &   2.606 &   3.466 &   4.296 &   2.237 &   3.546 &   4.323 & \textemdash \\
\hline
\end{tabular}
\end{table*}

    \begin{table*}[htbp]
    \centering
    \caption{Percentage of the total X23 lattice energy supplied by the D4 dispersion correction,
    $(E_{\mathrm{total}} - E_{\mathrm{base}}) / E_{\mathrm{total}} \times 100\%$,
    computed from \cref{tab:x23-cohesive-energies-no-d4,tab:x23-d4-lattice-energies}.
    The final four rows give the class-averaged and overall means.}
    \label{tab:x23-d4-binding-fraction}
    \small
    \setlength{\tabcolsep}{4pt}
    \begin{tabular}{@{}c*{8}{c}@{}}
    \hline
    System & PBE & PBE0 & HSE06 & B3LYP & CAM-B3LYP & $\omega$B97X & $\omega$B97M & HF \\
    \hline
    1,4-Cyclohexanedione   &  68.2 &  66.2 &  64.8 &  87.8 &  64.6 &  69.5 &  71.3 &  98.0 \\
    Acetic acid            &  42.3 &  41.2 &  39.8 &  58.2 &  40.8 &  47.5 &  49.1 &  75.3 \\
    Adamantane             & 107.7 & 109.6 & 109.8 & 142.5 & 111.2 & 109.7 & 115.2 & 166.5 \\
    Ammonia                &  31.4 &  31.4 &  29.9 &  47.8 &  32.5 &  39.0 &  40.1 &  72.6 \\
    Anthracene             & 104.8 & 100.9 & 100.8 & 132.3 & 106.0 & 101.4 & 102.2 & 151.0 \\
    Benzene                &  93.6 &  91.7 &  90.9 & 124.7 &  97.0 &  93.0 &  96.1 & 140.8 \\
    Carbon dioxide         &  73.6 &  68.6 &  66.7 &  91.2 &  60.6 &  71.8 &  75.0 &  91.2 \\
    Cyanamide              &  31.0 &  30.5 &  29.3 &  44.5 &  31.7 &  37.5 &  36.7 &  62.8 \\
    Cytosine               &  41.9 &  40.7 &  39.5 &  55.9 &  41.7 &  45.4 &  45.4 &  69.7 \\
    Ethyl carbamate        &  47.5 &  47.0 &  45.5 &  64.4 &  47.2 &  52.0 &  53.8 &  79.3 \\
    Formamide              &  32.7 &  31.7 &  30.4 &  45.3 &  31.9 &  37.2 &  37.6 &  60.4 \\
    Imidazole              &  45.5 &  45.2 &  44.1 &  63.0 &  47.5 &  50.3 &  51.2 &  82.6 \\
    Naphthalene            & 105.6 & 101.7 & 100.9 & 134.8 & 107.2 & 102.4 & 103.4 & 153.4 \\
    Oxalic acid ($\alpha$) &  47.8 &  44.8 &  42.9 &  59.4 &  41.0 &  50.4 &  50.5 &  69.8 \\
    Oxalic acid ($\beta$)  &  45.0 &  43.3 &  41.6 &  58.4 &  40.5 &  49.8 &  50.7 &  73.9 \\
    Pyrazine               &  75.2 &  75.4 &  73.8 &  99.2 &  77.2 &  79.7 &  82.1 & 122.9 \\
    Pyrazole               &  52.1 &  51.4 &  50.2 &  72.1 &  53.9 &  57.6 &  58.1 &  94.5 \\
    Triazine               &  74.0 &  73.5 &  72.3 &  95.6 &  74.2 &  75.4 &  79.1 & 103.7 \\
    Trioxane               &  71.6 &  71.7 &  70.1 &  91.6 &  67.0 &  72.7 &  76.9 & 110.1 \\
    Uracil                 &  44.0 &  42.8 &  41.6 &  57.9 &  43.3 &  48.1 &  48.0 &  71.9 \\
    Urea                   &  31.3 &  29.9 &  28.7 &  42.3 &  29.7 &  35.5 &  35.5 &  56.6 \\
    Hexamine               &  84.6 &  81.3 &  80.1 & 108.0 &  82.7 &  83.8 &  86.2 & 121.0 \\
    Succinic acid          &  45.1 &  43.7 &  42.4 &  61.2 &  43.3 &  50.5 &  52.3 &  81.5 \\
    \hline
    Mean (Dispersion)      &  85.9 &  84.1 &  83.0 & 110.8 &  84.8 &  85.9 &  88.7 & 125.9 \\
    Mean (H-bond)          &  39.4 &  38.2 &  36.7 &  53.5 &  37.6 &  44.4 &  45.1 &  70.2 \\
    Mean (Mixed)           &  45.9 &  45.0 &  43.8 &  62.2 &  46.6 &  50.3 &  50.7 &  79.7 \\
    Mean (All)             &  60.7 &  59.3 &  58.1 &  79.9 &  59.7 &  63.5 &  65.1 &  96.1 \\
    \hline
    \end{tabular}
    \end{table*}

\clearpage
\bibliographystyle{apsrev4-2}
\bibliography{ref}